\documentclass[11pt,a4paper]{article}

\usepackage[utf8]{inputenc}
\usepackage[T1]{fontenc}
\usepackage[english]{babel}

\usepackage{amsmath}
\usepackage{amssymb}
\usepackage{amsfonts}
\usepackage{mathtools}
\usepackage{bm}
\usepackage{braket}

\usepackage{graphicx}
\usepackage{subcaption}
\usepackage{booktabs}
\usepackage{cite}
\usepackage{authblk}
\usepackage{geometry}
\usepackage{xcolor}

\usepackage[
colorlinks=true,
linkcolor=blue,
citecolor=blue,
urlcolor=blue
]{hyperref}

\title{Two-Qubit Collision Models and Bell States}

\author[1]{Elif YUNT\thanks{elif.yunt@tau.edu.tr}}
\author[2]{Kuzey RODOPLU\thanks{rodoplu23@itu.edu.tr}}

\affil[1]{\small Department of Energy Science and Technology,
	Turkish-German University, 34820 Beykoz,
	Istanbul, Türkiye}

\affil[2]{\small Department of Physics Engineering,
	Istanbul Technical University, 34467 Maslak,
	Istanbul, Türkiye}

\date{}

\begin{document}
	
	\maketitle

	\begin{abstract} We investigate the Bell states generated in a system of two interacting qubits, when the system is in contact with an environment through one of the qubits. The open system interacts with the environment via the ZZ interaction. The interaction with the environment is modeled with the aid of the quantum collision model and leads to population redistribution and loss of coherence. We consider two different Hamiltonians for the system interactions; the XX interaction, which leads to maximal entanglement in the even-parity subspace $\{\ket{00}_\text{s},\ket{11}_\text{s}\}$ subspace, and an exchange interaction which entangles qubits maximally in the odd-parity subspace $\{\ket{01}_\text{s},\ket{10}_\text{s}\}$ subsapace provided the initial system states are chosen accordingly.  We derive the Kraus opearators for our selected models and show that the state of the system remains in the initial subspace even when the interaction with the environment is turned on, preserving the type of Bell-like state generated via the system interaction. We also give numerical simulation results for the related models and additionaly provide a configuration that supports generation of the four different Bell states pointing out the role of the state of the environmental ancilla state.  
	
	\end{abstract}

	\section{Introduction}
	
	Collision models \cite{CICCARELLO2022} provide a versatile framework for describing open quantum system dynamics. In these models, the interaction of the system with the environment is modeled as a series of repeated interactions between the system and environmental degrees of freedom. They have been widely employed in both Markovian and non-Markovian processes to model information and decoherence dynamics of an open system. Some of these areas include quantum homogenization, where the state of the system gradually approaches the initial state of the environment through repeated interactions \cite{PhysRevA.65.042105,Saha2024,Karpat2025}, and information backflow processes \cite{PhysRevA.89.052120,Nichele2026,Lalita2026} of the information previously transferred to the environment from the system. Therefore, they are also very suitable to investigate the thermalization processes in quantum thermodynamics \cite{PhysRevLett.88.097905,RamonEscandell2025,Arisoy2019} and to introduce a unifying frameworks of quantum and information thermodynamics \cite{Strasberg2017}. All qubit decoherences have been classified in \cite{PhysRevA.72.022110}. Recently, a collision-model-based approach for preparing Bell-like states in a network of three qubits was proposed in \cite{YUNT2026132139}. Inspired by this proposal, we investigate in this manuscript bipartite entanglement generation in a system of two interacting qubits sequentially coupled to an ancillary qubit within a Markovian collision model.
	
	We show that a compatible choice of the initial system state and the system interaction determine an invariant subspace in the collision model, effectively reducing the four-dimensional two-qubit system Hilbert space to a two-dimensional one. Within this subspace, the ZZ-type interaction with the environmental ancilla leaves associated subspaces unchanged, allowing different microscopic interactions to produce identical bipartite entanglement generation dynamics. Thus, even in the presence of environmental interactions associated with population redistribution and coherence loss, highly entangled bipartite states can be captured in their associated invariant subspaces. We further investigate the role of the initial ancilla state through a numerical example, where the interaction with the environment is through an XX-type coupling and characterize the resulting Bell-like states.
	
	The paper is organized as follows: In Section 2, we introduce the two-qubit system and the system–environment interaction Hamiltonians. In Section 3, we describe the quantum collision model, the Kraus operator representation of the reduced dynamics, and the measures used to characterize entanglement and Bell-state generation. In Section 4, we present the analytical and numerical results, discuss the equivalence of the effective dynamics within the invariant subspaces, and investigate the role of the initial ancilla state in Bell-state generation. Finally, in Section 5, we summarize our main findings and present our conclusions.
	
	\section{Model}
\begin{figure}[htbp]
		\centering
		\includegraphics[width=0.8\linewidth]{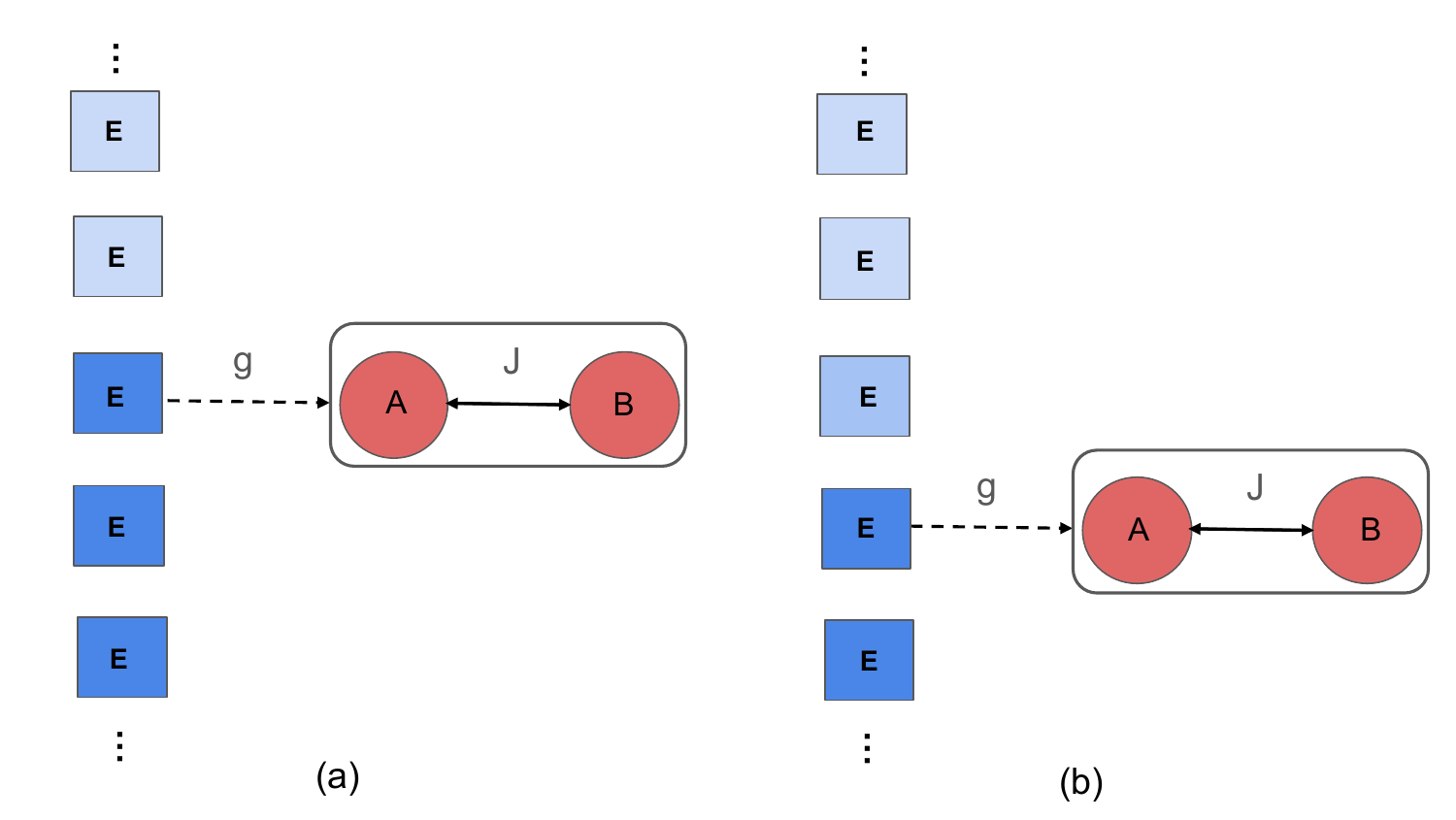}
		\caption{The system is composed of two qubits A and B interacting with a coupling strength J. (a) At time $t,$ the system qubit A interacts with an environmental qubit (ancilla) E. (b) At time $t+\Delta t,$ the system interacts with another identically prepared ancilla. The previous ancilla is discarded and no correlations between the system and the environment build up.  Light blue coloured ancillas depict discarded ancillas, and dark blue ones are either interacting or yet to interact with the system. The system is coupled to the environment with a constant coupling strength $g>J.$}
		\label{fig:fig1}
	\end{figure}

	We consider a minimal model of two  qubits A and B, interacting with a coupling strength $J$ as shown in Fig.\ref{fig:fig1}. We consider the following interaction Hamiltonians for the two-qubit system:
	\begin{eqnarray}
		H_{\mathrm{xx}} &=& J\sigma_x^A \sigma_x^B, \label{eq:Hxx}\\
		H_{\mathrm{ex}} &=& J\left(
		\sigma_+^A \sigma_-^B + \sigma_-^A \sigma_+^B
		\right)\label{eq:Hex}.
	\end{eqnarray}
	Throughout the manuscript, $\sigma_i$ with $i=x,y,z$ denote the Pauli matrices, and $\sigma_\pm$ denote the raising/lowering operators. 
	The interaction given by the Hamiltonian Eq.(\ref{eq:Hxx}) couples the x-components of the first qubit A and the second qubit B. It has the capacity to generate entanglement between the two qubits, as the system evolves unitarily  starting out from an initial pure state.
	
	The exchange interaction given by the Hamiltonian Eq.(\ref{eq:Hex}) conserves the total excitation number while allowing coherent excitation exchange between the two qubits. This interaction also generates entanglement between two unitarily evolving qubits, provided the initial pure state is appropriately chosen. 
	
	The environment is taken as a collection of ancilla qubits identically prepared in a superposition state and interacts with the system only through the qubit A. The interaction with a single environmental qubit is given by the Hamiltonian 
	\begin{equation}
		H_{\textit{int}}=g\sigma_z^E \sigma_z^A,
		\label{eq:Hint}
	\end{equation}
	where $g$ is the environmental coupling strength and E labels the ancilla qubit. At each time step $\Delta t,$ the ancilla interacts with the qubit A via Eq. (\ref{eq:Hint}) and then is discarded as elaborated in the next section. Such an interaction with the environment leads to both dephasing and population redistribution in the system initial state.  The total system consisting of the environment and the two qubits evolves unitarily through the time-evolution given by
	\begin{equation}
		U(\Delta t)=e^{-iH\Delta t}, \quad H= H_{\textit{S}}+H_{\textit{int}} 
		\label{Eq:U}
	\end{equation}
	where H is the total system Hamiltonian and $H_\textit{S}$ is given either by Eq.(\ref{eq:Hxx}) or Eq.(\ref{eq:Hex}).
	In the next $\Delta t$ step, a fresh ancilla comes into interaction and the system state is updated.
	
	\section{Methods}
	\subsection{Collision Model}
	We adopt the collison model depicted in Fig.\ref{fig:fig1}. The environmental qubits (ancillas) are identically prepared in an equally weighted superposition state $\ket{e_0}=\ket{+}_\text{E}$ and carry an initial coherence. At each interaction step, only one environmental qubit interacts with the system and then is discarded so that no correlations build between the system and the ancilla. The initially uncorrelated system--environment state is given by
	\begin{equation}
		\rho_{SE}(0)=\rho_S(0)\otimes\rho_E(0).
	\end{equation}
	It evolves unitarily with time,
	\begin{equation}
		\rho_{SE}(t)=U(t)\rho_{SE}(0)U^\dagger(t),
	\end{equation}
	and the reduced state of the system after this joint evolution
	$U(t)$ is given by
	\begin{equation}
		\rho_S(t)=\operatorname{Tr}_E
		\left[
		U(t)\left(\rho_S(0)\otimes\rho_E(0)\right)
		U^\dagger(t)
		\right],
	\end{equation}
	where $\operatorname{Tr}_E$ shows the tracing-out operation of the environmental ancilla.
	\subsection{Kraus Operator Representation}
	This reduced evolution can equivalently be expressed in the
	Kraus operator-sum form \cite{CICCARELLO2022,Kraus1983, NielsenChuang2010}.,
	\begin{equation}
		\rho_S(t)=\mathcal{E}[\rho_S(0)]
		=\sum_\mu K_\mu(t)\rho_S(0)K_\mu^\dagger(t),
		\label{Eq:Krausrho}
	\end{equation}
	where $K_\mu(t)$ are the Kraus operators acting on the
	Hilbert space of the system. These operators satisfy the
	completeness relation
	\begin{equation}
		\sum_\mu K_\mu^\dagger(t)K_\mu(t)=I_S,
	\end{equation}
	which guarantees trace preservation. Together with the
	operator-sum structure, this condition ensures that the
	dynamical map $\mathcal{E}$ is completely positive and
	trace preserving (CPTP). Individual Kraus operators are not
	unitary for open systems, and their representation is generally
	not unique.
	
	For an environment initially prepared in a pure state
	$|e_0\rangle$, the Kraus operators can be obtained directly
	from the joint unitary evolution as
	\begin{equation}
		K_\mu(t)={}_\text{E}\langle e_\mu|U(t)|e_0\rangle_\text{E},
		\label{Eq:Kraus}
	\end{equation}
	where $\{|e_\mu\rangle\}$ is an orthonormal basis of the
	environmental Hilbert space.
	The Kraus representation thus provides a convenient
	description of the reduced system dynamics without explicitly
	tracking the environmental degrees of freedom.
	In a collision model, the environment interacts with the system through successive ancilla collisions\cite{CICCARELLO2022}.
	When each ancilla is reset to the same initial state before
	every collision, and no system--ancilla correlations are
	retained between collisions, each interaction induces the
	same quantum channel  given by $\mathcal{E}$. The reduced state after $n$th collisions is therefore given by
	\begin{equation}
		\rho_S^{(n)}=\mathcal{E}^n[\rho_S^{(0)}],
		\label{Eq:Krausstate_n}
	\end{equation}
	or, equivalently,
	\begin{equation}
		\rho_S^{(n+1)}
		=\sum_\mu K_\mu\rho_S^{(n)}K_\mu^\dagger,
	\end{equation}
	where n designates the collision number. This repeated application of an identical CPTP map describes a discrete-time, memoryless (Markovian) evolution, in which the state of the system after each collision depends only on its state immediately before that collision. In this study, we explicitly derive the Kraus operators for the related collision model of the two-qubit system and the associated states of the system  resulting from the interaction with the environment.
	
	\subsection{Quantifying Bipartite Entanglement}
	
	We quantify entanglement through concurrence, which is an entanglement monotone \cite{Bennett1996,Wootters1998}. For a general mixed state $\rho$ of two qubits, the concurrence is defined as~\cite{Wootters1998}
	\begin{align}
		\mathsf{C}_{\textit{AB}}=\text{max}(0, \lambda_1-\lambda_2-\lambda_3-\lambda_4 )
	\end{align}
	where $\lambda_1>\lambda_2>\lambda_3>\lambda_4$ are the eigenvalues of the matrix $R=\sqrt{\rho \tilde{\rho}}$, in descending order and $\tilde{\rho}$ is the spin-flipped density matrix~\cite{Wootters2001}.
	When the density matrix of the quantum state has an X-form, with nonzero entries confined only to the main diagonal
	and anti-diagonal, concurrence has an especially easy form and is given by \cite{Yu:2007bwc}
	\begin{equation}
		\mathsf{C}_{\textit{AB}} = 2\max(0,
		\lvert \rho_{23} \rvert - \sqrt{\rho_{11} \rho_{44}},
		\lvert \rho_{14} \rvert - \sqrt{\rho_{22} \rho_{33}}) 
		\label{Eq:ConcurrenceXstate}
	\end{equation} 
	When the system is maximally entangled concurrence is equal to one, and when the system is in a separable state, its concurrence is zero.
	The Bell States \cite{NielsenChuang2010} are maximally entangled two-qubit states, and their density matrices are in the X-form. The algebraic structure of two-qubit X states has been characterized
	previously in \cite{Rau2009}. They form a basis for the two-qubit system. As a result of the collision model discussed in the manuscript, the two-qubit system achieves the Bell-like states given by
	\begin{eqnarray}
		\ket{\Phi^\pm} &=& \frac{1}{\sqrt{2}}
		\left(\ket{00} \pm i \ket{11}\right),\label{Eq:Phistates} \\ \label{Eq:Psistates}
		\ket{\Psi^\pm} &=& \frac{1}{\sqrt{2}}
		\left(\ket{01} \pm i\ket{10}\right) .
	\end{eqnarray}
	To quantify the preparation of a specific target state,
	the fidelity with respect to a target state can be evaluated
	\cite{Jozsa1994}. For a normalized pure reference state
	$\ket{\chi}$, this reduces to
	\begin{equation}
		F_\chi(t)=\bra{\chi}\rho_{AB}(t)\ket{\chi}.
		\label{eq:fidelity}
	\end{equation}
	For the collision dynamics, we evaluate this quantity
	at $t=n\Delta t$. The fidelity satisfies $0\leq F_\chi\leq1$, with
	$F_\chi=1$ indicating exact preparation of the target
	state. The concurrence quantifies the amount of
	entanglement and fidelity measures the overlap with the
	targeted reference state, which is one of the Bell states in the models considered in this investigation.
	
	\section{Results}
	\subsection{XX Interaction and Even-parity Subspace: $\ket{\Phi^\pm}$ States}
	Our system consists of two qubits initially prepared in the pure state $\rho^{(0)}_{AB}$ and interacting via Eq.(\ref{eq:Hxx}).
	The environmental ancilla interacts with qubit A via Eq.(\ref{eq:Hint}), so the total open system is given by the Hamiltonian
	\begin{equation}
		H_1 = J \sigma_x^A \sigma_x^B + g\sigma_z^E \sigma_z^A.
		\label{Eq:HxxHzz}
	\end{equation}
	The computational basis associated with the environmental ancilla is $\{\ket{e_0}=\ket{0}_E, \ket{e_1}=\ket{1}_\text{E}\}$ with projection operators given by 
	\begin{equation}
		\mathbb{P}^{\textit{E}}_0=\ket{0}_\text{E}\bra{0}, \ \ \mathbb{P}^{\textit{E}}_1=\ket{1}_\text{E}\bra{1}.
		\label{Eq:ProjectionOps}
	\end{equation}
	They satisfy 
	\begin{equation}
		\mathbb{P}^{\textit{E}}_i\mathbb{P}^{\textit{E}}_j=\mathbb{\delta}_{ij}\mathbb{P}^{\textit{E}}_i, \ \ \mathbb{P}^{\textit{E}}_0+\mathbb{P}^{\textit{E}}_1=\mathbb{I},
		\label{Eq:ProjectionIdentities}
	\end{equation}
	with $i,j=0,1.$ 
	Using the spectral decomposition of the environmental operator $\sigma_z^E=\mathbb{P}^{\textit{E}}_0-\mathbb{P}^{\textit{E}}_1$, Eq.(\ref{Eq:HxxHzz}) can be decomposed into two Hamiltonians
	\begin{equation*}
		H_1 =\mathbb{P}^{\textit{E}}_0\otimes H^{xx}_{+}+\mathbb{P}^{\textit{E}}_1\otimes H^{xx}_{-}
	\end{equation*}
	where
	\begin{equation}
		H^{xx}_{+}= J \sigma_x^A \sigma_x^B + g\sigma_z^A, \quad H^{xx}_{-}= J \sigma_x^A \sigma_x^B - g\sigma_z^A,
		\label{Eq:H2Sectors_xx}
	\end{equation}
	and $[H^{xx}_{+},H^{xx}_{-}]\neq 0$. The unitary time evolution given in Eq. (\ref{Eq:U}) can then be expressed in terms of the two Hamiltonians given in Eq.(\ref{Eq:H2Sectors_xx}) as
	\begin{equation}
		U_1(\Delta t) =\mathbb{P}^{E}_0\otimes U^{xx}_{+}+\mathbb{P}^{E}_1 \otimes U^{xx}_{-}
		\label{U_ev_decomposed}
	\end{equation}
	where $U^{xx}_{\pm}$ is given by
	\begin{equation*}
		U^{xx}_{\pm}(\Delta t)=e^{-iH^{xx}_{\pm} \Delta t}=\mathbb{I}\cos(\Omega \Delta t)-i\frac{H^{xx}_{\pm}}{\Omega}\sin(\Omega \Delta t)
	\end{equation*}
	Here $\Omega= \sqrt{J^2+g^2}.$ In order to obtain Eq. (\ref{U_ev_decomposed}), we expand the exponential in series and use the projection operator identities in Eq.(\ref{Eq:ProjectionIdentities}). Here, we note that $H_1^2=\Omega^2\mathbb{I},$ since the interaction and system terms in Eq.(\ref{Eq:HxxHzz}) anticommute, e.g. $\{J\sigma_x^A \sigma_x^B, g\sigma_z^E \sigma_z^A\}= 0.$ 
	
	The reason we use $\Delta t$ instead of $t$ is that each collision
	lasts for a fixed duration $\Delta t$, after which the ancilla is
	reset to its initial state $\ket{+}$. Thus, $U_{\pm}$ describe the evolution during a single collision, while the total elapsed time after $n$
	collisions is $t=n\Delta t$.
	In the collision model, tracing out the ancilla after each collision yields the reduced dynamics of the two-qubit system. Analogously, one can use the Kraus-Operator representation to obtain the state of the system after each interaction with the environment as given in Eq.(\ref{Eq:Krausrho}) which can be expressed in terms of the Kraus operators. We compute them according to Eq.(\ref{Eq:Kraus}): 
	\begin{eqnarray}
		K^{xx}_0&={}_\text{E}\bra{0}U^{xx}(\Delta t)\ket{+}_\text{E}
		=\frac{1}{\sqrt{2}}U^{xx}_+(\Delta t),\label{Eq:Kraus0}\\
		K^{xx}_1&={}_\text{E}\bra{1}U^{xx}(\Delta t)\ket{+}_\text{E}
		=\frac{1}{\sqrt{2}}U^{xx}_-(\Delta t).\label{Eq:Kraus1}
	\end{eqnarray}
	We note again that the ancilla is prepared in a superposition state so that $\ket{e_0}=\ket{+}.$ It can easily be verified that the Kraus operators
	satisfy the completeness relation $\sum_i K^{xx\dagger}_i K^{xx}_i=\mathbb{I}$
	showing that the map is trace preserving. We note that $K^{xx}_i$ are not unitary operators, which is compatible with the open system dynamics. Eq.(\ref{Eq:Kraus0}) and Eq.(\ref{Eq:Kraus1}) give the effect of the environmental interaction during only one collision; however, since each collision is identical, they are valid for all consecutive collisions.
	
	Since the Hamiltonian preserves the subspace spanned by
	$\ket{00}_\text{s}$ and $\ket{11}_\text{s}$, the system evolves within this
	two-dimensional subspace and can be treated as an effective qubit.
	We therefore use the Bloch representation of qubit channels
	to describe this state with three real coordinates,
	$x$, $y$, and $z$. This simplifies the repeated-collision dynamics:
	each collision acts through the same matrix $M$, so that
	$\vec r_n=M^n\vec r_0$\cite{Ruskai2002CPTP}.
	
\begin{figure}[h!]
		\subfloat[]{\includegraphics[width=0.48\linewidth]{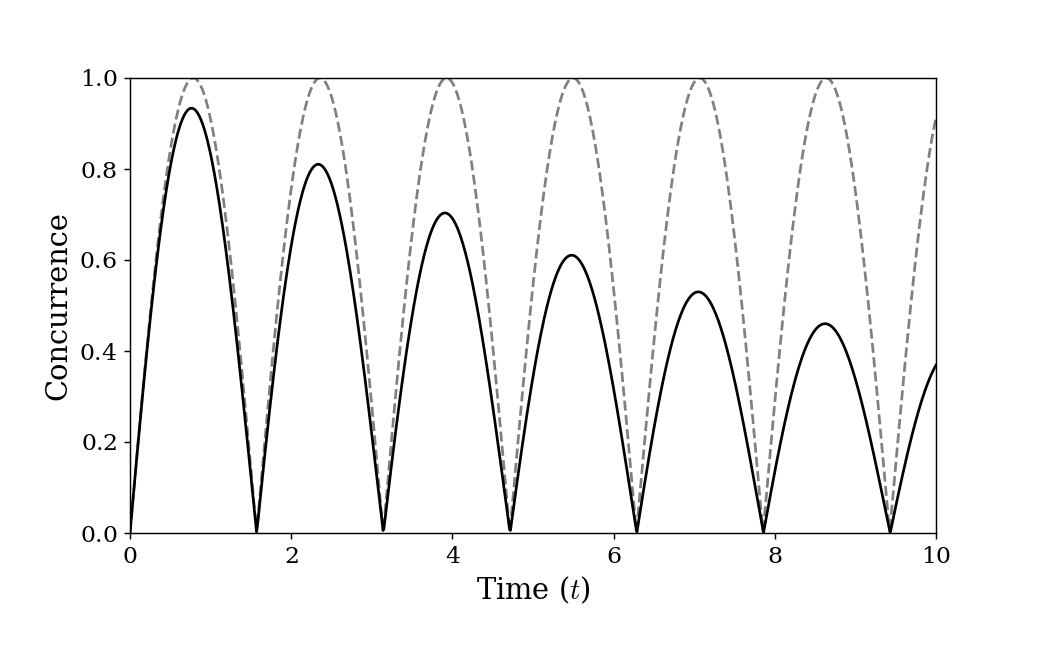}\label{fig:fig2a}}%
		\hfill
		\subfloat[]{\includegraphics[width=0.48\linewidth]{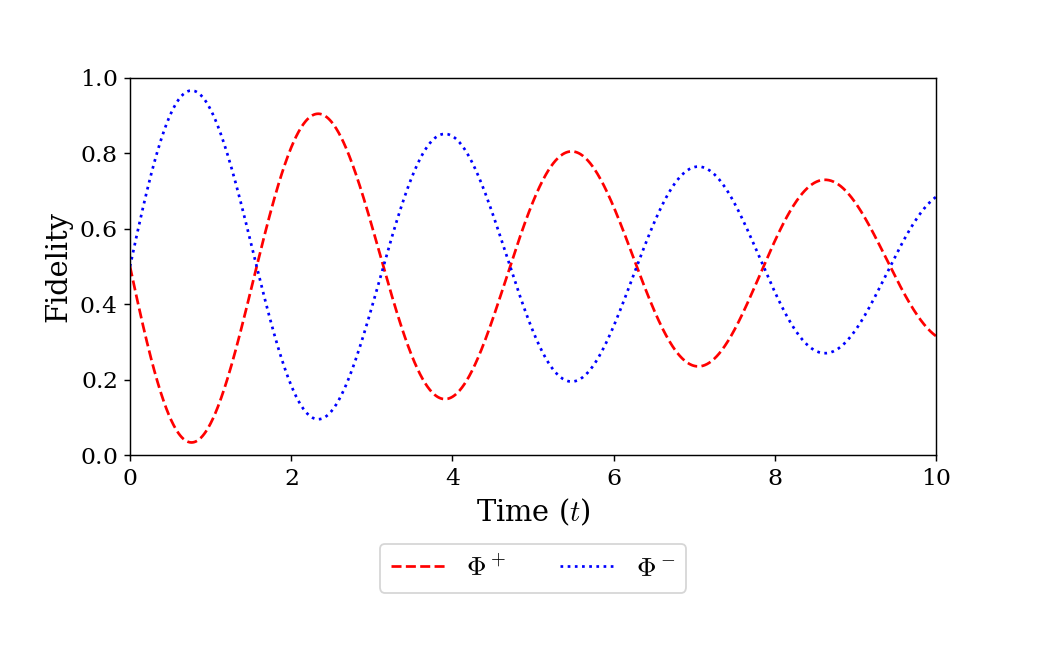}\label{fig:fig2b}}%
		\caption{(Color online) The system and ancilla initial states are $\ket{00}_\text{s}$ and $\ket{+}_\text{E}$ respectively. The total Hamiltonian is  $H_1 = J \sigma_x^A \sigma_x^B + g\sigma_z^E \sigma_z^A$ with $J=1$ and $g=3.$ The elapsed time after $n$ collisions is $t=n\Delta t$ with $\Delta t=0.01$. The displayed collision trajectories are evaluated for 1000 collisons, corresponding to $0\leq t\leq10$. (a) Concurrence vs Time,  closed system (grey, dashed) and open system (black, solid) (b) Fidelity of $\ket{\Phi^\pm}$ states vs Time. The plot shows that at successive concurrence peaks, 
			$\psi_{\textit{AB}}$ alternates between the 
			$\ket{\Phi^-}$ and $\ket{\Phi^+}$ states, 
			corresponding to odd- and even-numbered peaks, respectively.}
		\label{fig:fig2}
	\end{figure}

	We now take an arbitrary initial state and obtain the state of the system after a single interaction with the environment ancilla through the Hamiltonian given by Eq.(\ref{eq:Hint}). The computational basis of the two-qubit system is $\mathcal{B}_\text{s}=\{\ket{00}_\text{s},\ket{01}_\text{s},\ket{10}_\text{s}, \ket{11}_\text{s}\}.$  The initial density matrix of the system is chosen such that it has components only in the subspace spanned by $\ket{00}_\text{s}$ and $\ket{11}_\text{s}.$ This allows the initial system state to be expressed as a Bloch vector as $\vec{r}_0=x_0\hat{i}+y_0\hat{j}+z_0\hat{k}$. The initial system state thus is given in terms of these coordinates as
	\begin{equation*}
		\rho^{(0)}_{AB} = \frac{1}{2} \begin{pmatrix}
			1 +z_0 & 0 & 0 & x_0 - i y_0 \\
			0&0&0&0\\
			0&0&0&0\\
			x_0 + i y_0 & 0 & 0 & 1 - z_0
		\end{pmatrix}
		\label{Eq:ArbitraryStateMatrix}
	\end{equation*}
	where $x_0$, $y_0$, and $z_0$ are real and satisfy
	$x_0^2+y_0^2+z_0^2\leq1$. 
	The state of the system after the first collision is calculated using the Kraus operators obtained in Eq.(\ref{Eq:Kraus0}) and Eq.(\ref{Eq:Kraus1}). It is equal to
	\begin{eqnarray}
		\rho^{(1)}_{AB} = \mathcal{E}(\rho^{(0)}_{AB}) &=& K_0 \rho^{(0)}_{AB} K_{0}^{\dagger} + K_1 \rho_0 K_{1}^{\dagger} \\
		&=& \frac{1}{2}(U^+\rho^{(0)}_{AB}(U^+)^\dagger + U^-\rho^{(0)}_{AB}(U^-)^\dagger).
	\end{eqnarray}
	We note that $\mathcal{E}$ is a random-unitary channel and is also unital. The density matrix of the system after the first collision is,
	\begin{equation*}
		\rho^{(1)}_{AB} =  \frac{1}{2} \begin{pmatrix}
			1 +z_1 & 0 & 0 & x_1 - i y_1 \\
			0&0&0&0\\
			0&0&0&0\\
			x_1 + i y_1 & 0 & 0 & 1 - z_1
		\end{pmatrix}
	\end{equation*}
	Here, $\alpha=g/\Omega$, $\beta = J/\Omega$ and $\theta= \Omega \Delta t$. Then, the components of the Bloch vector $\vec{r}_1=x_1\hat{i}+y_1\hat{j}+z_1\hat{k}$ are given by
	\begin{eqnarray}
		x_1 &=& x_0 \left( 1-2\alpha^2\sin^2\theta \right), \\
		y_1 &=& y_0 \cos{2\theta} -z_0\beta\sin{2\theta},\\
		z_1 &=& z_0 \left(1-2\beta^2\sin^2{\theta}  \right) +y_0 \beta\sin{2\theta}.
	\end{eqnarray}
	We can construct a matrix $M$ that acts on the Bloch vector through $\vec{r}_1 = M \vec{r}_0$ as
	\begin{equation}
		M = \begin{pmatrix}
			1-2\alpha^2\sin^2\theta & 0 & 0\\
			0 & \cos{2\theta} & -\beta\sin{2\theta} \\
			0 & \beta \sin{2 \theta} & 1-2\beta^2\sin^2{\theta}
		\end{pmatrix}
		\label{Eq:Mmatrix}
	\end{equation}
	The state of the system after the $n$th collision can be calculated from Eq.(\ref{Eq:Krausstate_n}) since all the collision channels are equivalent, so that
	the whole collision model is equivalent to repeated application of
	the same reduced channel $\mathcal{E}$ \cite{CICCARELLO2022}.
	The system state after $n$ collisions is therefore
	\begin{equation*}
		\rho^{(n)}_{AB}
		=\mathcal{E}^{n}\left(\rho^{(0)}_{AB}\right).
	\end{equation*}
	Also we can generalize this result as $\vec{r}_n = M^n \vec{r}_0$ to find the state after $n$ collisions using the M-vector given in Eq.(\ref{Eq:Mmatrix}).
	\begin{equation}
		\rho^{(n)}_{\textit{AB}} = \frac{1}{2}\begin{pmatrix}
			1+z_n&0&0&x_n - iy_n\\
			0&0&0&0\\
			0&0&0&0\\
			x_n+iy_n &0&0& 1-z_n
		\end{pmatrix}.
		\label{Eq:Rho_n_xx}
	\end{equation}
	Here, the Bloch vector components satisfy the following recursion relation:
	\begin{eqnarray}
		x_n &=& \left( 1-2\alpha^2\sin^2\theta \right)x_{n-1} , \nonumber \\
		y_n &=& (\cos{2\theta})y_{n-1} -\beta(\sin{2\theta})z_{n-1},\nonumber \\
		z_n &=&  \left(1-2\beta^2\sin^2{\theta}  \right)z_{n-1} + \beta(\sin{2\theta})y_{n-1}.
		\label{Eq:Recursion_n_collisions}
	\end{eqnarray}
	The concurrence of this state can be calculated using Eq.(\ref{Eq:ConcurrenceXstate}) since Eq.(\ref{Eq:Rho_n_xx}) is an X-state. The conncurence
	\begin{equation*}
		\mathsf{C}^{(n)}_{\textit{AB}}=|x_n + iy_n| = |\sqrt{x_{n}^2 + y_{n}^2}|
	\end{equation*}
	contains contributions only from the off-diagonal terms in Eq.(\ref{Eq:Rho_n_xx}). Next, we give an explicit example taking the initial system state as $\rho^{(0)}_{AB}=\ket{00}\bra{00}$ and show that the first and second collisions satisfy the recursion relations given in Eq.(\ref{Eq:Recursion_n_collisions}).
	The corresponding initial Bloch coordinates for this initial state choice are
	$(x_0,y_0,z_0)=(0,0,1)$. Using the $M$-matrix, we obtain
	\begin{equation}
		\begin{aligned}
			x_1 &= 0,\\
			y_1 &= -\beta\sin(2\theta),\\
			z_1 &= 1-2\beta^2\sin^2\theta,
		\end{aligned}
		\label{Eqs:XXBlochVector1}
	\end{equation}
	where $\beta=J/\Omega$, $\Omega=\sqrt{J^2+g^2}$, and
	$\theta=\Omega\Delta t$. Therefore, represented in the computational Basis $\mathcal{B}_\text{s}$, the system state after the first collision is
	\begin{equation*}
		\rho^{(1)}_{AB}
		=
		\begin{pmatrix}
			1-\beta^2\sin^2\theta
			& 0 & 0
			& \dfrac{i\beta}{2}\sin(2\theta)\\
			0 & 0 & 0 & 0\\
			0 & 0 & 0 & 0\\
			-\dfrac{i\beta}{2}\sin(2\theta)
			& 0 & 0
			& \beta^2\sin^2\theta
		\end{pmatrix}.
	\end{equation*}
	We note that the concurrence after the first collision is
	\begin{equation*}
		\begin{aligned}
			\mathsf{C}^{(1)}_{AB}=|y_1|=\left|\beta\sin(2\theta)\right|=\frac{J}{\Omega}
			\left|\sin(2\Omega\Delta t)\right|.
		\end{aligned}
	\end{equation*}
	For the second collision, the ancilla is reset to $\ket{+}$,
	and the same channel $\mathcal{E}$, given using the Kraus Operators in Eq. (\ref{Eq:Kraus0}) and Eq. (\ref{Eq:Kraus1}), acts but this time on $\rho^{(1)}_{AB}$ as $\vec{r}_2=M\vec{r}_1$. The components of the $\vec{r}_2=(x_2,y_2,z_2)$ are calculated as
	\begin{equation}
		\begin{aligned}
			x_2 &= 0,\\
			y_2 &= -2\beta\sin(2\theta)
			\left(\cos^2\theta-\beta^2\sin^2\theta\right),\\
			z_2 &= \left(1-2\beta^2\sin^2\theta\right)^2
			-\beta^2\sin^2(2\theta).
		\end{aligned}
		\label{Eqs:XXBlochVector2}
	\end{equation}
	The equations Eq.(\ref{Eqs:XXBlochVector1}) and Eq.(\ref{Eqs:XXBlochVector2}) satisfy the recursion relations Eq.(\ref{Eq:Recursion_n_collisions}). The concurrence after the second collision is
	\begin{equation*}
		\begin{aligned}
			\mathsf{C}^{(2)}_{AB}=|y_2|=2\left|\beta\sin(2\theta)\left(\cos^2\theta-\beta^2\sin^2\theta\right)\right|.
		\end{aligned}
	\end{equation*}
	In Fig.~\ref{fig:fig2a}, we show the results for concurrence for $n=1000$ collisions. 
	Throughout the numerical calculations, we set $\hbar=1$, $J=1$, and $\Delta t=0.01$.
	The environmental coupling strength is taken as $g=3.$ 
	For the collision dynamics, the elapsed time after $n$ collisions is $t=n\Delta t$ corresponding to $0\leq t\leq10$. We see a damped oscillation with time for concurrence, compatible with the interaction with the environment. As depicted in Fig.~\ref{fig:fig2b} every peak of the fidelity plot corresponds to a peak of concurrence depicted in Fig.~\ref{fig:fig2a}, we obtain alternating fidelity maxima between every other peak of concurrence.
	\subsection{Exchange Interaction and Odd-Parity Subspace: $\ket{\Psi^\pm}$ States}
	
	In this section, we consider exchange interaction, Eq.(\ref{eq:Hex}), for the two qubit system initially prepared in the pure state $\rho^{(0)}_{AB}.$
	The environmental ancilla prepared in $\ket{E}=\ket{+}$ interacts with qubit A via Eq.(\ref{eq:Hint}) so the total open system is given by the Hamiltonian
	\begin{equation}
		H_2=J\left(\sigma_+^A\sigma_-^B+\sigma_-^A\sigma_+^B\right)
		+g\sigma_z^E\sigma_z^A.
		\label{Eq:H2}
	\end{equation}
	We use the same procedure used in the previous section to decompose Eq.(\ref{Eq:H2}) into two parts
	\begin{equation*}
		H_2=\mathbb{P}_0^E\otimes H^{\textit{ex}}_+
		+\mathbb{P}_1^E\otimes H^{\textit{ex}}_-,
	\end{equation*}
	where the  projection operators are defined in Eq.(\ref{Eq:ProjectionOps}) and
	\begin{equation*}
		H^{\textit{ex}}_\pm
		=J\left(\sigma_+^A\sigma_-^B+\sigma_-^A\sigma_+^B\right)
		\pm g\sigma_z^A.
	\end{equation*}
	Each collision lasts for a fixed duration $\Delta t$,
	after which the ancilla is traced out and reset to $\ket{+}$.
	The unitary operator for a single collision is
	\begin{equation*}
		U^{\textit{ex}}(\Delta t)
		=\mathbb{P}_0^E\otimes U^{\textit{ex}}_+
		+\mathbb{P}_1^E\otimes U^{\textit{ex}}_-,
	\end{equation*}
	where $U^{\textit{ex}}_\pm$ are given by
	\begin{equation*}
		U^{\textit{ex}}_\pm=e^{-iH_\pm\Delta t}=
		\begin{pmatrix}
			e^{\mp ig\Delta t}&0&0&0\\
			0&\cos\theta\mp i\alpha\sin\theta&-i\beta\sin\theta&0\\
			0&-i\beta\sin\theta&\cos\theta\pm i\alpha\sin\theta&0\\
			0&0&0&e^{\pm ig\Delta t}
		\end{pmatrix},
	\end{equation*}
	where $\alpha=\frac{g}{\Omega}.$
	The Kraus operators for this evolution are given by
	\begin{equation}
		\begin{aligned}
			K^{\textit{ex}}_0&={}_\text{E}\bra{0}U^{\textit{ex}}(\Delta t)\ket{+}_\text{E}
			=\frac{1}{\sqrt{2}}U^{\textit{ex}}_+,\\
			K^{\textit{ex}}_1&={}_\text{E}\bra{1}U^{\textit{ex}}(\Delta t)\ket{+}_\text{E}
			=\frac{1}{\sqrt{2}}U^{\textit{ex}}_-.
		\end{aligned}
		\label{}
	\end{equation}
	These operators satisfy
	$\sum_iK_i^\dagger K_i=\mathbb{I}$, ensuring that
	the map is trace preserving.
	The Hamiltonian preserves the subspace spanned by
	$\ket{01}$ and $\ket{10}$. We therefore describe the system
	as an effective qubit and introduce an arbitrary initial
	density matrix within this subspace:
	\begin{equation*}
		\rho^{(0)}_{AB}=\frac{1}{2}
		\begin{pmatrix}
			0&0&0&0\\
			0&1+z_0&x_0-iy_0&0\\
			0&x_0+iy_0&1-z_0&0\\
			0&0&0&0
		\end{pmatrix},
	\end{equation*}
	After the first collision, the system state is
	\begin{equation*}
		\begin{aligned}
			\rho^{(0)}_{AB}
			&=\mathcal{E}^{\textit{ex}}(\rho^{(0)}_{AB})
			=\sum_iK^{\textit{ex}}_i\rho^{(0)}_{AB}K^{\textit{ex}\dagger}_i\\
			&=\frac{1}{2}
			\begin{pmatrix}
				0&0&0&0\\
				0&1+z_1&x_1-iy_1&0\\
				0&x_1+iy_1&1-z_1&0\\
				0&0&0&0
			\end{pmatrix},
		\end{aligned}
	\end{equation*}
	with
	\begin{equation*}
		\begin{aligned}
			x_1&=x_0\left(1-2\alpha^2\sin^2\theta\right),\\
			y_1&=y_0\cos(2\theta)-z_0\beta\sin(2\theta),\\
			z_1&=z_0\left(1-2\beta^2\sin^2\theta\right)
			+y_0\beta\sin(2\theta).
		\end{aligned}
	\end{equation*}
	The Bloch coordinates thus transform according to
	$\vec{r}_1=M\vec{r}_0$, where
	\begin{equation*}
		M=
		\begin{pmatrix}
			1-2\alpha^2\sin^2\theta&0&0\\
			0&\cos(2\theta)&-\beta\sin(2\theta)\\
			0&\beta\sin(2\theta)&1-2\beta^2\sin^2\theta
		\end{pmatrix}.
	\end{equation*}
	Since the ancilla is reset to $\ket{+}$ after each collision,
	the same channel acts at every step. Consequently,
	\begin{equation*}
		\rho^{(n)}_{AB}=\mathcal{E}^n(\rho^{(0)}_{AB}),
		\qquad
		\vec{r}_n=M^n\vec{r}_0.
	\end{equation*}
	The density matrix after $n$ collisions is
	\begin{equation*}
		\rho^{(n)}_{AB}=\frac{1}{2}
		\begin{pmatrix}
			0&0&0&0\\
			0&1+z_n&x_n-iy_n&0\\
			0&x_n+iy_n&1-z_n&0\\
			0&0&0&0
		\end{pmatrix},
	\end{equation*}
	and its concurrence is
	\begin{equation*}
		\mathsf{C}^{(n)}_{AB}
		=2\left|\rho^{(n)}_{23}\right|
		=\sqrt{x_n^2+y_n^2}.
	\end{equation*}
	The total elapsed time is $t=n\Delta t$, assuming
	instantaneous resets. Since $J$, $g$, and $\Delta t$ are fixed throughout the collision 
	dynamics, the recurrence relation for $x_n$ can be written as
	$x_n = \lambda^n x_0$ where $\lambda = 1-2\alpha^2\sin^2\theta.$
	For $|\lambda|<1$, the $x$-component gradually decays and vanishes in the asymptotic limit,
	\begin{equation}
		\lim_{n\rightarrow\infty} x_n = 0.
	\end{equation}
	Furthermore, if $x_0=0$, as in the initial states considered in this study, $x_n$ remains zero throughout the collision dynamics. 
	Consequently, the concurrence is determined solely by the $y$-component of the effective Bloch vector,
	\begin{equation}
		C_{AB}^{(n)} = |y_n|.
	\end{equation}
	
	The Bloch matrix $M$ is identical to Eq.(\ref{Eq:Mmatrix}). The effective bases are $\{\ket{00}_\text{s},\ket{11}_\text{s}\}$ for the XX system interaction and $\{\ket{01}_\text{s},\ket{10}_\text{s}\}$ for the exchange-type system interaction. Since the same matrix acts on an arbitrary initial Bloch vector, the two effective qubit channels are identical under this identification of their bases.
	
\begin{figure}
		\centering
		\subfloat[]{\includegraphics[width=0.5\linewidth]{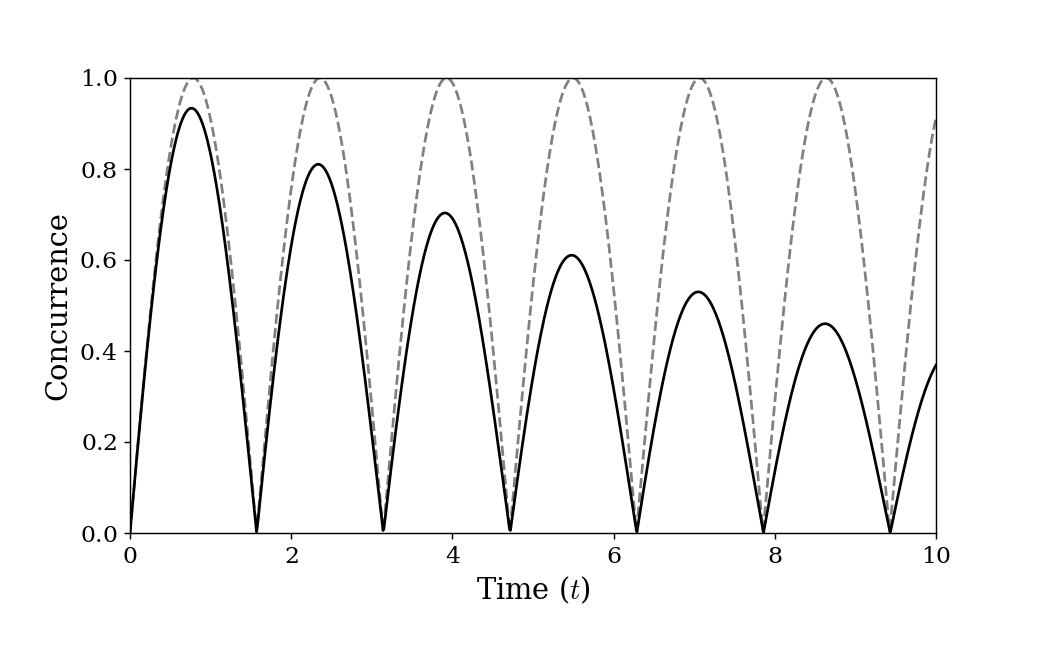}\label{fig:fig3a}}%
		\hfill
		\subfloat[]{\includegraphics[width=0.5\linewidth]{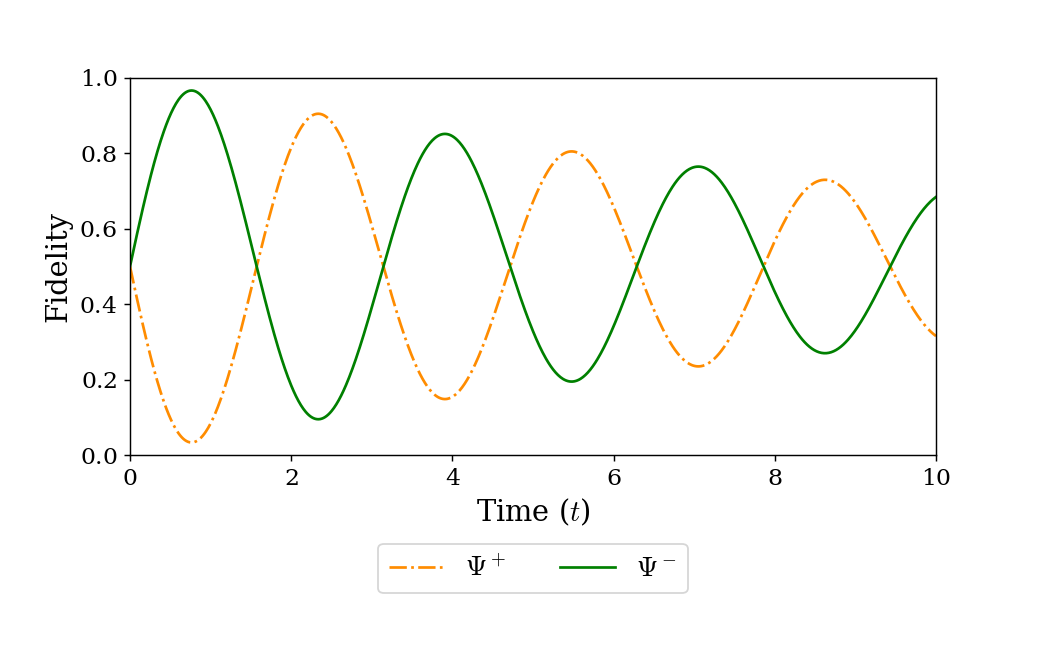}\label{fig:fig3b}}%
		\caption{(Color online) The system and ancilla initial states are 
			$\ket{01}_\text{s}$ and $\ket{+}_\text{E}$, respectively. The total Hamiltonian is 
			$H_2 = J(\sigma_+^A \sigma_-^B + \sigma_-^A \sigma_+^B) 
			+ g\sigma_z^E \sigma_z^A$ with $J=1$ and $g=3$. 
			The elapsed time after $n$ collisions is $t=n\Delta t$ 
			with $\Delta t=0.01$. The displayed collision trajectories 
			are evaluated for 1000 collisions, corresponding to 
			$0\leq t\leq10$. 
			(a) Concurrence vs Time, closed system (grey, dashed) 
			and open system (black, solid). 
			(b) Fidelity of $\ket{\Psi^\pm}$ states vs Time. 
			The plot shows that at successive concurrence peaks, 
			$\psi_{\textit{AB}}$ alternates between the 
			$\ket{\Psi^-}$ and $\ket{\Psi^+}$ states, 
			corresponding to odd- and even-numbered peaks, respectively.}

		\label{fig:fig3}
	\end{figure}

	The XX and exchange interactions are not themselves unitarily equivalent in the four dimensional Hilbert space spanned by the computational bases, however, their reduced dynamics in their respective subsapaces, namely $\{\ket{00}_\text{s},\ket{11}_\text{s}\}$ and $\{\ket{01}_\text{s},\ket{10}_\text{s}\}$ are locally unitarily equivalent. Consequently, although the physical density matrices occupy different subspaces, they produce the same collision-by-collision evolution of Bloch-vector components, and lead to identical entanglement dynamics. The numerical simulation results for the exchange system interaction leading to $\ket{\Psi_\pm}$ Bell states are shown in Fig.~\ref{fig:fig3}.
	\subsection{Coherent Driving and All Four Bell States}
\begin{figure}
		\centering
		\subfloat[]{%
			\includegraphics[width=0.48\linewidth]{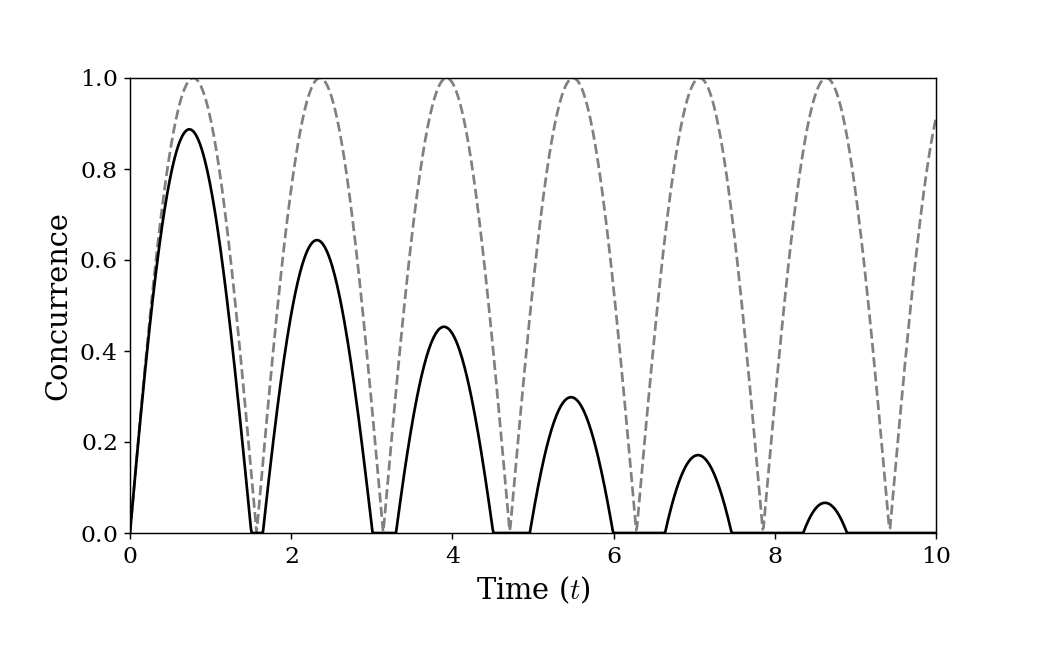}%
			\label{fig:fig4a}%
		}
		\hfill
		\subfloat[]{%
			\includegraphics[width=0.48\linewidth]{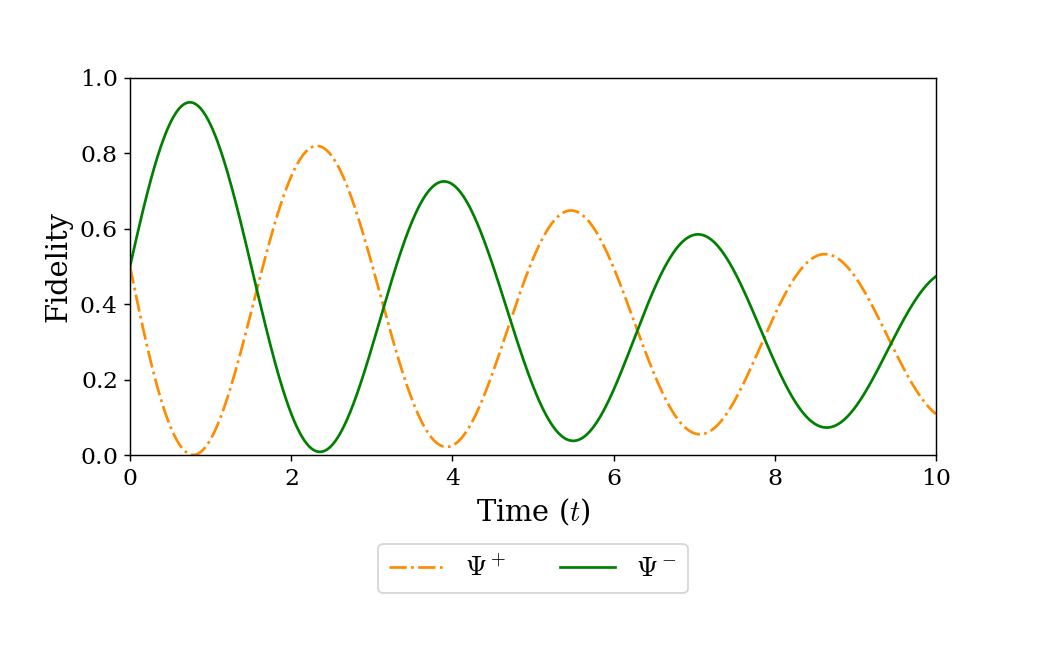}%
			\label{fig:fig4b}%
		}
		\caption{(Color online) The system and ancilla initial states are $\ket{01}_\text{s}$ and $\ket{0}_\text{E}$, respectively. The total Hamiltonian is 
			$H = J(\sigma_+^A\sigma_-^B+\sigma_-^A\sigma_+^B)
			+g\sigma_x^E\sigma_x^A$ with $J=1$ and $g=3$. 
			The elapsed time after $n$ collisions is $t=n\Delta t$ 
			with $\Delta t=0.01$. The displayed collision trajectories 
			are evaluated for 1000 collisions, corresponding to 
			$0\leq t\leq10$. 
			(a) Concurrence vs Time, closed system (grey, dashed) 
			and open system (black, solid). 
			(b) Fidelity of $\ket{\Psi^\pm}$ states vs Time. 
			At successive concurrence peaks, the fidelity alternates 
			between maxima for the $\ket{\Psi^-}$ and $\ket{\Psi^+}$ 
			states, corresponding to odd- and even-numbered peaks, 
			respectively.}    
		\label{fig:fig4}
	\end{figure}

	We next consider an illustrative numerical example, where the system qubits interact via exchange interaction as in the previous section and the environmental interaction is of XX type:
	\begin{equation*}
		H_g=g\sigma_x^E\sigma_x^A.
	\end{equation*}
	The initial state of the system qubits is taken as $\rho^{(0)}_{AB}=\ket{01}\bra{01}.$ The exchange interaction in the system entangles the qubits in time starting out from this initial state as shown in Fig.~\ref{fig:fig4a}. The highly entangled states found by inspecting the concurrence maxima in Fig.\ref{fig:fig4a} are $\Psi$-states given by Eq.(\ref{Eq:Psistates}).
	We investigate two different initial ancilla states in this section, namely $\ket{E}=\ket{0}$ and $\ket{E}=\ket{+}$, which lead to distinct concurrence dynamics. 
	
	For the $\ket{E}=\ket{0}$ ancilla initial state, the concurrence exhibits damped oscillations, as shown in Fig.~\ref{fig:fig4a}.
	The revival amplitudes progressively decrease, while
	the minima develop into increasingly broad intervals
	of zero concurrence. The oscillations are therefore
	separated by intervals during which the system is
	unentangled, rather than by isolated zero crossings.
	The corresponding fidelities with the maximally entangled
	reference states $\ket{\Psi^\pm}$ are shown in Fig.~\ref{fig:fig4b}. The two fidelity curves exhibit alternating maxima,
	with decreasing peak heights over the displayed
	time interval.
	
\begin{figure}
		\centering
		\subfloat[]{%
			\includegraphics[width=0.48\linewidth]{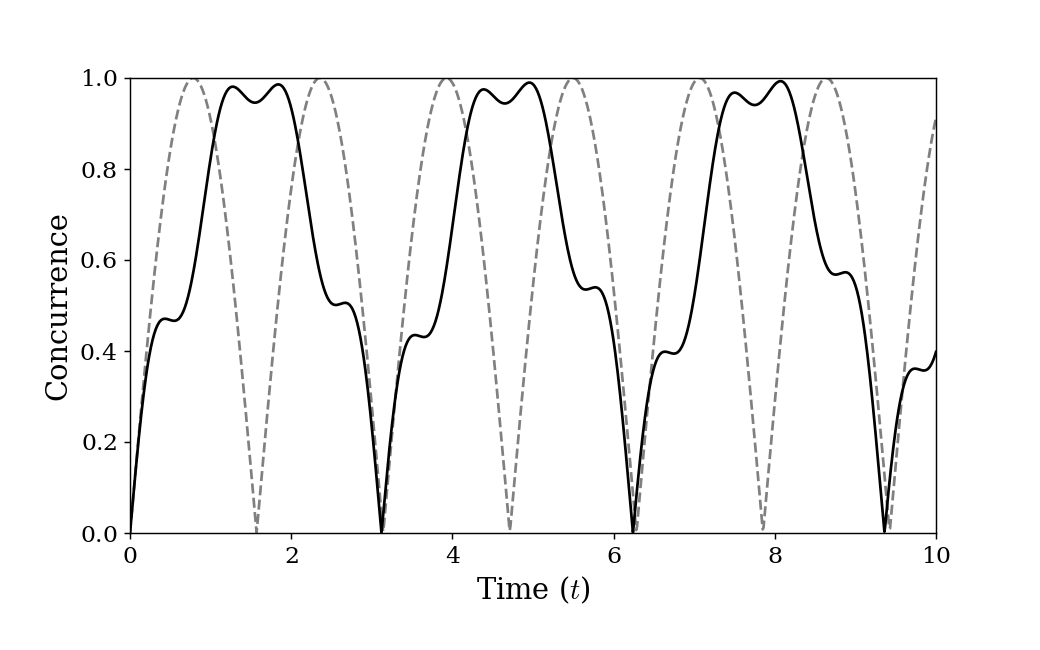}%
			\label{fig:fig5a}%
		}
		\hfill
		\subfloat[]{%
			\includegraphics[width=0.48\linewidth]{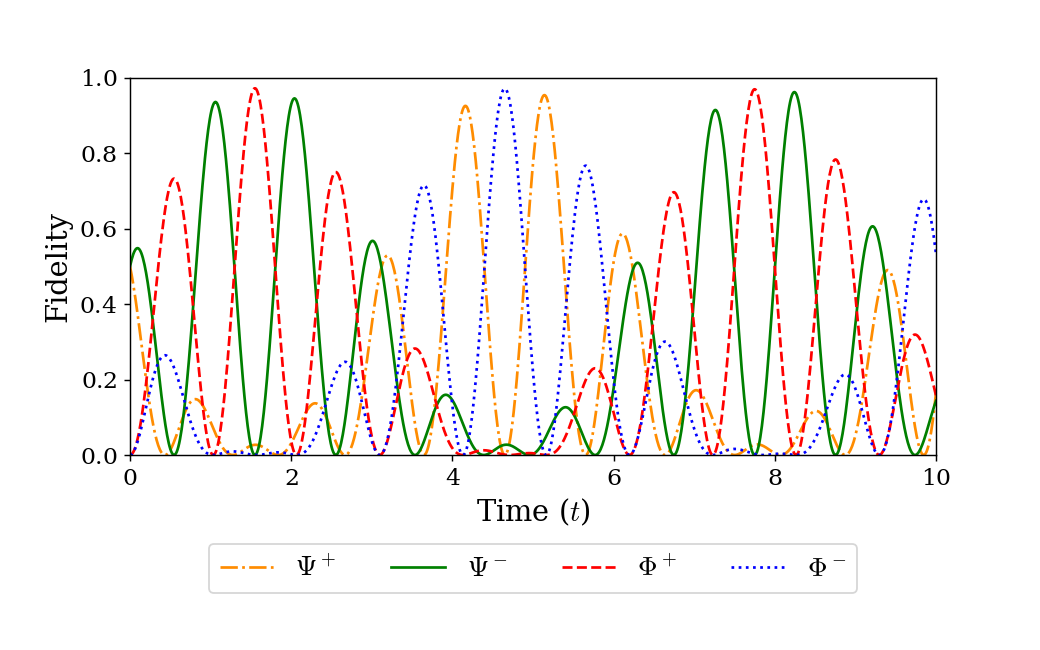}%
			\label{fig:fig5b}%
		}
		\caption{(Color online) The system and ancilla initial states are 
			$\ket{01}_\text{s}$ and $\ket{+}_\text{E}$, respectively. The total Hamiltonian is 
			$H=J(\sigma_+^A\sigma_-^B+\sigma_-^A\sigma_+^B)
			+g\sigma_x^E\sigma_x^A$ with $J=1$ and $g=3$. 
			The elapsed time after $n$ collisions is $t=n\Delta t$ 
			with $\Delta t=0.01$. 
			(a) Concurrence vs Time, closed system (grey, dashed) 
			and open system (black, solid). 
			(b) Fidelity of the four Bell states vs Time. 
			The system exhibits an alternating oscillatory behavior, 
			with the fidelity maxima initially alternating between 
			the $\ket{\Psi^-}$ and $\ket{\Phi^+}$ states, followed by 
			a transition to alternating fidelity maxima between 
			the $\ket{\Psi^+}$ and $\ket{\Phi^-}$ states.
		}
		\label{fig:fig5}
	\end{figure}

	For the $\ket{E}=\ket{+}$, the concurrence instead exhibits
	persistent oscillations, as shown in Fig.~\ref{fig:fig5a}. This arrangement generates all of the Bell-like states (Eq.(\ref{Eq:Phistates}) and Eq.(\ref{Eq:Psistates})) without the environmental interaction leading to decay, since the initial state of the environmental ancilla is prepared as $\ket{+}_\text{E},$ in an eigenstate of the environmental coupling operator $\sigma_x^E$. Consequently, the joint evolution of the two-qubit system and the ancilla governed by the Hamiltonian
	\begin{equation*}
		H_3=J\left(\sigma_+^A\sigma_-^B+\sigma_-^A\sigma_+^B\right)
		+g\sigma_x^E\sigma_x^A
	\end{equation*}
	factorizes and the evolution is effectively reduced to unitary dynamics governed by
	\begin{equation*}
		H^{eff}_{3}=J\left(\sigma_+^A\sigma_-^B+\sigma_-^A\sigma_+^B\right)
		+g\sigma_x^A.
	\end{equation*} 
	This choice of the environmental ancilla initial state leads to coherent driving rather than dissipation. Unlike the zz-interaction, the
	$\sigma_x^E\sigma_x^A$ interaction does not preserve
	the system subspace spanned by $\ket{01}$ and
	$\ket{10}$ allowing generation of all Bell-like states given in Eq.(\ref{Eq:Psistates}) and Eq.(\ref{Eq:Phistates}). To examine the resulting dynamics for the
	$\ket{E}=\ket{+}$ ancilla initial state, we also consider the fidelities of the maximally entangled reference states $\ket{\Phi^\pm}$ and $\ket{\Psi^\pm}$ (Fig.~\ref{fig:fig5b}). The fidelity curves display rapid oscillations within broader modulation patterns. These variations reveal structure in the state evolution that is not captured by concurrence evolution (Fig.~\ref{fig:fig5a}).
	\section{Conclusion}
	We show that a two-qubit system interacting via the XX interaction and initially in the state $\ket{00}_{AB}$ unitarily evolves to periodically achieve high-concurrence states confined to the even-parity subspace, $\mathcal{B}_{even}=\{\ket{00}_\text{s}, \ket{11}_\text{s}\},$ whereas the exchange interaction between qubits starting initially from the $\ket{01}_{AB}$ state confines high-concurrence states to the odd-parity subspace $\mathcal{B}_{odd}=\{\ket{01}_\text{s}, \ket{10}_\text{s}\}.$ 
	
	We model the open system via the collision model and choose the system environment interaction as $\sigma_z^E\sigma_z^A.$ Although the system–environment ZZ interaction modifies the population dynamics and induces coherence loss in the system, it preserves the parity structure of the system. Since it conserves parity, the even-parity subspace associated with the Hamiltonian Eq.~(\ref{Eq:HxxHzz}) and the the odd-parity subspace associated with Eq.~(\ref{Eq:H2}) remain invariant. Consequently, although the environmental interaction modifies the dynamics within each subspace, it does not induce transitions between the two parity sectors so that high-concurrence states remain in their associated subspaces. 
	
	We also show that despite their different microscopic interaction mechanisms and the distinct physical subspaces involved, the two models related to the XX and exchange interactions exhibit equivalent effective dynamics, leading to identical reduced dynamical maps and recurrence relations for the corresponding density matrix components. The Kraus operator representations are also given by similar unital maps.  Last, we give an example of an environmental interaction that does not conserve parity and show that in case of coherent driving, it is possible to generate all of the four Bell-like states in a single two-qubit collision model.
	\section*{Acknowledgment}
	Elif Yunt acknowledges support by the Scientific and Technological Research Council of Turkey (TÜBİTAK), Grant No.(125F164).


\end{document}